\documentclass[a4paper,11pt]{article}
\usepackage{jheppub}
\usepackage{CJK}
\usepackage{tikz}
\usetikzlibrary{decorations.markings,arrows.meta}
\usepackage{float,graphbox}

\usepackage{amsmath,amssymb,mathtools,bm,mathrsfs}
\usepackage{booktabs,array}
\usepackage[T1]{fontenc}
\usepackage{lmodern,microtype}
\usepackage{xcolor}
\usepackage{shuffle}

\DeclareMathOperator{\Gr}{Gr}

\newcommand{\br}[1]{\langle #1\rangle}
\newcommand{\Sym}{\mathcal S}

\newcommand{\res}{\operatorname{Res}}

\begin{document}

\begin{CJK*}{UTF8}{}
\CJKfamily{gbsn}

\title{\fontsize{19pt}{23pt}\selectfont Symbols From Yangian Symmetry Beyond NMHV}

\author[a]{Qu Cao (曹趣),}
\emailAdd{caoqu@westlake.edu.cn}
\author[b,c]{Marcus Spradlin,}
\emailAdd{marcus\_spradlin@brown.edu}
\author[b]{Yichao Tang (唐一朝),}
\emailAdd{yichao\_tang@brown.edu}
\author[b]{Anastasia Volovich}
\emailAdd{anastasia\_volovich@brown.edu}
\author[a]{and Liang Zhang (张亮)}
\emailAdd{zhangliang@westlake.edu.cn}

\affiliation[a]{Department of Physics, School of Science, Westlake University, Hangzhou 310030, China}
\affiliation[b]{Department of Physics, Brown University, Providence, RI 02912, USA}
\affiliation[c]{Brown Center for Theoretical Physics and Innovation, Brown University, Providence, RI 02912, USA}

\abstract{
We describe a strategy for computing amplitudes beyond NMHV in planar $\mathcal{N}=4$
super-Yang-Mills theory using the anomalous Ward identity for the level-one Yangian generator $Q^{(1)}$, parity conjugate to the $\bar{Q}$-equation. As an application, we determine the previously unknown symbol of the two-loop eight-point N${}^2$MHV superamplitude. We independently reproduce the result using a symbol bootstrap and perform several additional checks against results in the literature.
}

\maketitle
\end{CJK*}


\section{Introduction}

In recent years we have seen enormous progress in our understanding of the mathematical structure of, and our ability to explicitly compute, multiloop scattering amplitudes in planar $\mathcal{N}=4$ supersymmetric Yang-Mills (SYM) (see~\cite{Arkani-Hamed:2022rwr} for a review). To date, almost all multiloop amplitude calculations in SYM theory have been obtained via one of two methods.

One is the symbol bootstrap~\cite{Dixon:2011pw,Drummond:2014ffa,Dixon:2014iba,Dixon:2015iva,Dixon:2016nkn,Caron-Huot:2019vjl} (see~\cite{Caron-Huot:2020bkp} for a review), which is applicable to any amplitude that belongs to the class of multiple polylogarithm functions~\cite{goncharov1995polylogarithms} and can therefore be assigned a symbol~\cite{Goncharov:2010jf}. The tools of symbology turn the computation of any such amplitude into a finite (though potentially very large) linear algebra problem, provided one knows, or has an educated guess for, the symbol alphabet to start with. The hypothesis~\cite{Golden:2013xva} that all symbol letters of six- and seven-point amplitudes in SYM theory are cluster variables of the $\Gr(4,6)$ and $\Gr(4,7)$ cluster algebras is supported by all available evidence to date, and has enabled these amplitudes (or their symbols) to be computed to very high loop order: the six-point MHV amplitude through 8 loops~\cite{Dixon:2023kop} (see also the recent 9-loop results of~\cite{he_2026_22800071, Claude:2026cosmic9}), the six-point NMHV amplitude through 7 loops~\cite{Dixon:2026sjg}, the seven-point MHV and NMHV amplitudes through 5 loops~\cite{He:2025tyv}. Understanding the all-loop structure of $n \ge 8$ symbol alphabets, which are much richer than those for $n < 8$, is an interesting open problem.

The second method is the so-called $\bar{Q}$-equation~\cite{Caron-Huot:2011dec}, an anomalous Ward identity for one of the fermionic generators of the $\mathfrak{psu}(2,2|4)$ dual superconformal symmetry, which relates (first) derivatives of $L$-loop amplitudes to data that can be computed from lower-loop amplitudes and can therefore in principle be solved recursively. Almost all data currently available on symbol alphabets for $n \ge 8$ particle amplitudes has been obtained from the $\bar{Q}$-equation. So far, use of the $\bar{Q}$-equation~\cite{Caron-Huot:2011zgw,He:2019jee,He:2020vob,Li:2021bwg} has been confined to MHV and NMHV amplitudes because $\bar{Q}$ has a kinematically nontrivial kernel starting in the N${}^2$MHV sector, so it does not by itself provide enough information to fully determine amplitudes.

The spacetime parity conjugate of the $\bar{Q}$-equation is the anomalous Ward identity~\cite{Caron-Huot:2011dec} for the level-one generator $Q^{(1)}$ of the Yangian symmetry~\cite{Drummond:2010qh}. In this paper we put to practical use, for the first time, both the $\bar{Q}$- and $Q^{(1)}$-equations, which combined have no nontrivial kernel at symbol level. As an application of our approach, we determine the symbol of the two-loop eight-point BDS-subtracted superamplitude $R^{(2)}_{8,2}$.

This paper is organized as follows. In Sec.~\ref{sec:ward} we review the $\bar{Q}$- and $Q^{(1)}$-equations and outline our use of them to calculate the symbol of $R^{(2)}_{8,2}$. In Sec.~\ref{sec:bootstrap} we explain how to obtain the same result from a symbol bootstrap using an ansatz alphabet. Sec.~\ref{sec:checks} describes several checks of our result, including the extended Steinmann relations, the $\mathbb{R}^{1,1}$ kinematic limit, and multi-Regge kinematics. We conclude in Sec.~\ref{sec:outlook} with a discussion and open problems.

\section{The Yangian symmetry approach}
\label{sec:ward}

\subsection{Review of the Ward identities}

We work in momentum supertwistor space with $n$ coordinates $\mathcal{Z}_i = (Z_i^a \mid \chi_i^A)$, taking the dual superconformal algebra~\cite{Drummond:2008vq} as the level-zero subalgebra of the Yangian $Y(\mathfrak{psu}(2,2|4))$. Its fermionic generators are
\begin{align}
    \label{eq:dual-fermionic-generators}
    Q_A^a = \sum_i Z_i^a \frac{\partial}{\partial \chi_i^A}\,,
    \qquad
    \bar{Q}_a^A = \sum_i \chi_i^A \frac{\partial}{\partial Z_i^a}\,.
\end{align}
The parity conjugate of the $\bar{Q}$-equation involves the level-one Yangian generator~\cite{Drummond:2010qh}
\begin{align}
    Q_A^{(1)a} = \frac{1}{2} \left( \sum_{i<j} - \sum_{j<i} \right)
    \left(
    Z_i^a \frac{\partial}{\partial Z_i^b}
    Z_j^b \frac{\partial}{\partial \chi_j^A}
    - Z_i^a \frac{\partial}{\partial \chi_i^B}
    \chi_j^B \frac{\partial}{\partial \chi_j^A}
    \right).
    \label{eq:Q1_def}
\end{align}

We consider the action of these generators on BDS-subtracted~\cite{Bern:2005iz} $n$-particle N${}^k$MHV superamplitudes
\begin{align}
    R_{n,k} = \frac{\mathcal{A}_{n,k}}{\mathcal{A}_{n,0}^{\rm BDS}} =
    \sum_{L \ge 0} g^{2 L} R_{n,k}^{(L)}\,,
    \label{eq:BDS}
\end{align}
where $g$ is the coupling constant, $L$ is the number of loops, and $\mathcal{A}_{n,0}^{\rm BDS}$ includes the MHV tree amplitude. We review all our conventions in Appendix~\ref{app:conventions}. The $R_{n,k}$ are infrared finite, dual conformally invariant, and annihilated by $Q_A^a$. However, their $\bar{Q}$ and $Q^{(1)}$ variations are anomalous. In~\cite{Caron-Huot:2011dec} the authors proposed all-loop Ward identities based on the fact that $\bar{Q}$ inserts a fermion on the edge of the dual super Wilson loop~\cite{Bullimore:2011kg,Caron-Huot:2011dec} which can be projected out from a collinear cusp insertion through the Wilson-loop OPE~\cite{Alday:2010ku}. If the momentum supertwistor associated to this insertion is parameterized in terms of three variables $\{ \epsilon, \tau, \sigma \}$ by
\begin{align}
    \label{eq:collinear_parameterization}
    \mathcal{Z}_{n+1} = \mathcal Z_n - \epsilon\mathcal Z_{n-1} + N_n\epsilon\tau\mathcal Z_1 + \sigma\epsilon^2\mathcal Z_2
\end{align}
with $N_n = \langle n{-}1\,n\,2\,3\rangle/\langle n\,1\,2\,3\rangle$ then the $\epsilon\to 0$ limit leads to the anomalous Ward identities
\begin{align}
    \bar Q^A_a R_{n,k} &= \frac{\Gamma_{\rm cusp}}{4}\sum_{\rm cyclic}(n-1\,n\,1)_aN_n\mathop{\rm Res}_{\epsilon=0}\epsilon{\rm d}\epsilon\int_0^\infty{\rm d}\tau({\rm d}^3\chi_{n+1})^A\left(R_{n+1,k+1}-R_{n,k}R^{(0)}_{n+1,1}\right)\,,\label{eq:barQ-Ward}\\
    Q^{(1)a}_{A}R_{n,k} &= \frac{\Gamma_{\rm cusp}}{4}\sum_{\rm cyclic}Z^a_n\lim_{\epsilon\to0}\int_0^\infty\frac{{\rm d}\tau}{\tau}\left(\frac{\partial R_{n+1,k}}{\partial\chi_{n+1}^A}-\sum_{1\le j<i\le n-3}C_{n,i,j}(\tau)\frac{\partial R_{n,k}}{\partial\chi^A_j}\right)\label{eq:Qone-Ward}
\end{align}
which we call the $\bar{Q}$- and $Q^{(1)}$-equations, respectively. Here $\Gamma_{\rm cusp} = 4 g^2 - \frac{4 \pi^2}{3} g^4 + \mathcal{O}(g^6)$ is the adjoint cusp anomalous dimension and
\begin{align}
    C_{n,i,j}(\tau) = \frac{\langle n\,\overline i\rangle\langle j\,\overline{i+1}\rangle-\langle n\,\overline{i+1}\rangle\langle j\,\overline i\rangle}{\langle n\,\overline i\rangle\langle n\,\overline{i+1}\rangle}\tau\frac{\rm d}{{\rm d}\tau}\log\frac{\langle n\,n+1\,i\,i+1\rangle}{\langle n\,n+1\,n-2\,n-1\rangle}\,.
\end{align}
The cyclic sums in~(\ref{eq:barQ-Ward}) and~(\ref{eq:Qone-Ward}) run over $n$ terms where $\mathcal{Z}_{n+1}$ is inserted along each of the $n$ edges of the $n$-gon. For concreteness, the terms written out correspond to inserting this leg between $n$ and $1$.

In general, the $\bar Q$- and $Q^{(1)}$-equations provide a system of differential equations for $R_{n,k}^{(L)}$ sourced by lower-loop amplitudes, which can in principle be solved recursively. Boundary data for this system of equations is provided by the collinear limits
\begin{align}
    \label{eq:kpreservingcollinear}
    k\text{-preserving:}&\quad\lim_{\epsilon\to0}R_{n+1,k}^{(L)}=R_{n,k}^{(L)}\,,\\
    k\text{-decreasing:}&\quad\lim_{\epsilon\to0}\frac{\int{\rm d}^4\chi_{n+1}R_{n+1,k}^{(L)}}{\int{\rm d}^4\chi_{n+1}[n-1\,n\,n+1\,1\,2]}=R_{n,k-1}^{(L)}\,.
\label{eq:kdecreasingcollinear}
\end{align}
The $\bar Q$ equation by itself is sufficient only for computing MHV and NMHV amplitudes because it has a nontrivial kernel starting in the N${}^2$MHV sector. For $2\leq k\leq n-6$, we need both $\bar Q$ and $Q^{(1)}$ to fully resolve the kernel; the only remaining ambiguity is a linear combination of Yangian invariants with kinematics-independent coefficients.

Two simplifications occur when we perform the computation at symbol level. First of all, we can replace $\Gamma_{\rm cusp}$ by $4 g^2$ because the higher-order corrections will lead to terms with powers of $\pi$ multiplying functions with lower transcendental weight and do not contribute to the symbol. In other words, we only need the symbols of $(L{-}1)$-loop amplitudes on the right-hand side in order to compute $\mathcal S(R_{n,k}^{(L)})$. At the same time, the joint kernel of $\bar{Q}$ and $Q^{(1)}$ is trivial at symbol level so no input from collinear limits is needed.

\subsection{General strategy}\label{sec:strategy}

The best-developed applications of the Ward identities use only the $\bar Q$-equation. For the octagon, this approach has allowed computation of the two-loop MHV and NMHV symbols~\cite{Caron-Huot:2011zgw,He:2019jee,He:2020vob} (see~\cite{Golden:2021ggj} for the MHV function) and the three-loop MHV symbol~\cite{Li:2021bwg}. However, there has been little progress beyond NMHV; to our knowledge, the only explicit result beyond one loop is the infrared-finite scalar component of $R_{8,2}^{(2)}$ computed via Feynman integrals~\cite{He:2022ujv}.

It is useful to recall why the $\bar{Q}$ equation has been so effective for $k < 2$. For amplitudes that involve only multiple polylogarithms, as we expect to be the case at least when $L \le 1$ or $k \le 1$ or $(L, k) = (2, 2)$, generalized unitarity suggests that the BDS-subtracted amplitude should be a linear combination
\begin{align}
    R^{(L)}_{n,k} = \sum_\alpha F_\alpha Y_\alpha
    \label{eq:ansatz}
\end{align}
of Yangian-invariant leading singularities $Y_\alpha$ with coefficients $F_\alpha$ that are dual conformally invariant functions of pure transcendental weight $2L$. As a first-order differential operator \eqref{eq:dual-fermionic-generators}, $\bar Q$ annihilates Yangian invariants and acts as a total derivative on the transcendental coefficients:
\begin{equation}
    \bar Q R_{n,k}^{(L)}=\sum_\alpha(\bar Q F_\alpha)Y_\alpha\,.
    \label{eq:barQ-derivation}
\end{equation}
On the other hand, the collinear integral on the right-hand side of the $\bar{Q}$-equation~(\ref{eq:barQ-Ward}) can be evaluated as a linear combination of weight-$2L{-}1$ functions $T_\beta$; for the special case of MHV and NMHV amplitudes, the Yangian invariants appearing are simple enough that one can recognize~\cite{Caron-Huot:2011dec,He:2020vob} the rational or algebraic factors multiplying the $T_\beta$'s as $\bar{Q}$-exact expressions, allowing the equation to be processed into the form
\begin{equation}
    \bar Q R_{n,k}^{(L)}=\sum_{\alpha,\beta}\left(T_\beta\,\bar Q\log L_{\alpha\beta}\right)Y_\alpha\,.
    \label{eq:barQ-RHS-schematic}
\end{equation}
We can interpret $\bar Q\log L_{\alpha\beta}$ as a total differential by identifying the fermionic variables $\chi_i^A$ with ${\rm d}Z_i^a$. Matching \eqref{eq:barQ-derivation} against \eqref{eq:barQ-RHS-schematic}, we immediately read off the symbol:
\begin{equation}
    \mathcal S(R_{n,k}^{(L)})=\sum_{\alpha,\beta}\left(\mathcal S(T_\beta)\otimes L_{\alpha\beta}\right)Y_\alpha+\ker\bar Q\,.
    \label{eq:barQ-symbol}
\end{equation}
Since $\ker\bar Q$ is trivial for MHV and NMHV (at symbol level), we conclude that the symbol is completely determined by the $\bar{Q}$-equation.

For the $Q^{(1)}$-equation the procedure is similar in principle. However, $Q^{(1)}$ is a second-order differential operator and although it annihilates the Yangian invariants there are mixed terms
\begin{align}
    Q^{(1)} R_{n,k}^{(L)} = \sum_\alpha [Q^{(1)}, F_\alpha] Y_\alpha
\end{align}
with one bosonic derivative on the $F_\alpha$ and one fermionic derivative on the $Y_\alpha$. In order to read off the symbol like in~(\ref{eq:barQ-symbol}), one would have to identify rational or algebraic quantities $\widetilde{L}_{\alpha\beta}$ in terms of which the right-hand side of the $Q^{(1)}$-equation could be massaged into the form
\begin{align}
    Q^{(1)} R_{n,k}^{(L)} = \sum_{\alpha,\beta} T_\beta [Q^{(1)}, \log \widetilde{L}_{\alpha \beta}]Y_\alpha\,.
\end{align}
In practice this seems a daunting task since one would have to expand everything over the basis of $\partial_{\chi_j} Y_\alpha$ rather than just $Y_\alpha$ as for the $\bar{Q}$ equation.

Instead we propose a procedure that is conceptually simple but heavy on bookkeeping, which can be offloaded to a computer. The idea is simply to write each Grassmann component of each Ward identity as a separate first-order differential equation on the coefficient functions $F_\alpha$. Concretely:
\begin{enumerate}
    \item Start with an ansatz of the form~(\ref{eq:ansatz}), where $\alpha$ runs over a basis of linearly independent Yangian invariants $Y_\alpha$ (we will use $N_Y$ to denote the size of this basis), with coefficients $F_\alpha$ that are functions of $3(n-5)$ independent dual conformally invariant cross ratios $u_m$.
    \item Compute both sides of the $\bar{Q}$ and $Q^{(1)}$ Ward identities; each separate Grassmann component of these equations will have the form
    \begin{align}
    \label{eq:component-PDE}
    \sum_{\alpha, m} M_{\alpha m}(u) \partial_m F_\alpha(u) = B(u)\,,
    \end{align}
    where $M_{\alpha m}(u)$ is a rational or algebraic function arising from the Grassmann projections of the Yangian invariants and the Ward generators and $B(u)$ is a weight-$(2L{-}1)$ function computable by performing collinear integrals of lower-loop data.
    \item This gives a large number, $\binom{4n}{4k+1}$ for $\bar{Q}$ and $\binom{4n}{4k-1}$ for $Q^{(1)}$, of linear equations for the $3(n-5) N_Y$ derivatives $\partial_m F_\alpha$. Solve them to express each $\partial_m F_\alpha$ as a linear combination of weight-$(2L{-}1)$ transcendental functions $T_\beta(u)$ with rational/algebraic prefactors:
    \begin{align}
    \partial_m F_\alpha(u) = \sum_\beta h_{\alpha m \beta}(u) T_\beta(u)\,.
    \end{align}
    \item Recognize the last entries: find the $L_{\alpha \beta}(u)$ for which
    \begin{equation}
        \label{eq:integration}
        \sum_m h_{\alpha m\beta}(u){\rm d}u_m = {\rm d}\log L_{\alpha\beta}(u)\,.
    \end{equation}
    We can always achieve this by integrating symbolically, but in practice it is often easier to come up with an educated guess for the symbol alphabet $\{ \ell_\lambda(u) \}$ and numerically determine the coefficients that allow the left-hand side of~(\ref{eq:integration}) to be expressed as
    \begin{equation}
        \label{eq:fit_to_alphabet}
        \quad\sum_mh_{\alpha m\beta}(u){\rm d}u_m=\sum_\lambda c_{\alpha\beta\lambda}{\rm d}\log\ell_\lambda(u)\,.
    \end{equation}
    \item Read off the symbol
    \begin{equation}
        \mathcal S(R_{n,k}^{(L)})=\sum_{\alpha,\beta,\lambda}c_{\alpha\beta\lambda}\left(\mathcal S(T_\beta(u))\otimes\ell_\lambda(u)\right)Y_\alpha
    \end{equation}
    and simplify.
\end{enumerate}
The only practical cost of this approach is that one must handle a large number of Grassmann components---a task that is tedious but entirely mechanical and well suited to automation.

\subsection{Result for \texorpdfstring{$\mathcal{S}(R_{8,2}^{(2)})$}{the 2-loop 8-point NNMHV symbol}}\label{sec:82}

We start by using the algorithm of~\cite{Arkani-Hamed:2012zlh,Bourjaily:2012gy} to enumerate all N${}^2$MHV Yangian invariants at eight points. These are given by all order-preserving relabelings of the first nine types shown in Table~1 of~\cite{Arkani-Hamed:2012zlh}. Altogether there are $180$ Yangian invariants; 176 of these are rational, of which 103 are linearly independent, and 4 are algebraic. The latter are given by
\begin{align}
    \frac{[A\,1\,2\,3\,4][B\,5\,6\,7\,8]}{1-\frac{\langle A456\rangle\langle B812\rangle}{\langle A412\rangle\langle B856\rangle}},\quad A=(78)\cap(56B),\quad B=(34)\cap(12A)\,,
\end{align}
shown in the ninth row of the table, which involves the four-mass box square root $\sqrt{\mathcal D_{1357}}$ and comes in two forms related by $\sqrt{\mathcal{D}} \mapsto - \sqrt{\mathcal{D}}$, together with their cyclic partners involving $\pm \sqrt{\mathcal D_{2468}}$. The combinations that are even under $\sqrt{\mathcal{D}} \mapsto - \sqrt{\mathcal{D}}$ are linearly related to the rational Yangian invariant combinations, while the odd combinations, which we will denote $B_{1357}$ and $B_{2468}$, are linearly independent. Altogether there are $N_Y = 103 + 2 = 105$ linearly independent Yangian invariants, as summarized in Table~\ref{tab:seeds}.

\begin{table}[H]
\centering\small
\begin{tabular}{@{}lc@{}}\toprule
Cyclic seed & Orbit size \\\midrule
$[1\,2\,(23)\cap(456)\,(234)\cap(56)\,6]\,[23456]$ & 8 \\
$[1\,2\,(23)\cap(457)\,(234)\cap(57)\,7]\,[23457]$ & 8 \\
$[1\,2\,(23)\cap(467)\,(234)\cap(67)\,7]\,[23467]$ & 8 \\
$[1\,2\,(34)\cap(567)\,(345)\cap(67)\,7]\,[34567]$ & 8 \\
$[1\,2\,(34)\cap(568)\,(345)\cap(68)\,8]\,[34568]$ & 8 \\
$[1\,2\,(34)\cap(578)\,(345)\cap(78)\,8]\,[34578]$ & 8 \\
$[1\,2\,(34)\cap(678)\,(346)\cap(78)\,8]\,[34678]$ & 8 \\
$[1\,2\,(35)\cap(678)\,(356)\cap(78)\,8]\,[35678]$ & 8 \\
$[1\,2\,(45)\cap(678)\,(456)\cap(78)\,8]\,[45678]$ & 8 \\
$[1\,3\,(45)\cap(678)\,(456)\cap(78)\,8]\,[45678]$ & 8 \\
$[1\,2\,3\,(345)\cap(67)\,7]\,[34567]$ & 8 \\
$[1\,2\,3\,(456)\cap(78)\,8]\,[45678]$ & 8 \\
$[1\,2\,(23)\cap(567)\,(235)\cap(67)\,7]\,[23567]$ & 4 \\
$[12348]\,[45678]$ & 4 \\
$B_{1357}$ & 2 \\
\bottomrule
\end{tabular}
\caption{A basis of N${}^2$MHV Yangian invariants at eight points. Each cyclic seed is a product of two momentum supertwistor five-brackets, except for the last which is described in the text. Altogether the 106 cyclic images of the seeds shown are overcomplete by one linear relation; to get a basis we can exclude one cyclic image of $[12348][45678]$.}
\label{tab:seeds}
\end{table}

For the terms in the cyclic sums of the Ward identities~\eqref{eq:barQ-Ward} and~\eqref{eq:Qone-Ward} where the inserted leg is between 8 and 1, we expand the scalar-box representations of $R_{9,3}^{(1)}$ and $R_{9,2}^{(1)}$~\cite{Bourjaily:2013mma} at fixed $\tau$ after the fermionic projections and then expand the integrand around $\epsilon=0$ and extract the $\epsilon^{-1}$ (resp., $\epsilon^0$) order for $\bar Q$ (resp., $Q^{(1)}$). We retain all $\log\epsilon$ divergent terms at the selected power of $\epsilon$, which will cancel after performing the $\tau$-integration and the cyclic sums~\cite{Caron-Huot:2011dec}.

The $\tau$-integration presents two complications that need to be dealt with. The first arises from the four-mass-box square roots in $R_{9,3}^{(1)}$ and $R_{9,2}^{(1)}$, and is easily solved by rationalization~\cite{He:2019jee}. The second arises from endpoint singularities at $\tau=0,\infty$, which appear for individual terms in the scalar-box expansion, and is handled by regularizing the integration domain $\tau\in(\delta,1/\delta)$ and taking the $\delta \to 0$ limit after summing all terms.

In practice we can numerically implement steps 2, 3, and 4 in the workflow described in Sec.~\ref{sec:strategy}. Specifically, we solve the 31,414,656 equations~\eqref{eq:component-PDE} numerically by plugging in random exact kinematic data to find the $9 \times 105 = 945$ quantities $h_{\alpha m \beta}$ for each independent weight-$(2L{-}1)$ transcendental function $T_\beta(u)$, which we find can be integrated (in practice, by solving~(\ref{eq:fit_to_alphabet}) numerically) to rational linear combinations of logarithms of the 208-letter symbol alphabet described in the next subsection. In this manner we obtain the symbol $\mathcal S(R_{8,2}^{(2)})$ recorded in an ancillary file. In order to manifest the cyclic symmetry, we choose to present our final result in terms of all 106 Yangian invariants shown in Table~\ref{tab:seeds} by cyclically averaging all terms in the family seeded by $[12348][45678]$.

\subsection{The symbol alphabet}\label{sec:alphabet}

\begin{figure}[H]
\centering
\includegraphics[width=\textwidth]{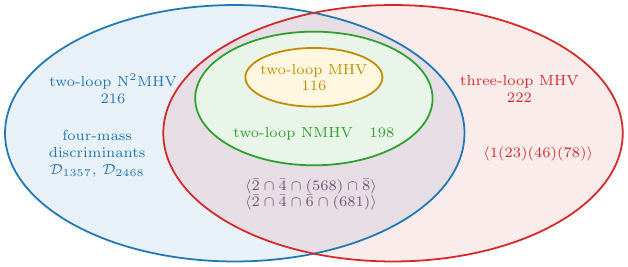}\par\medskip
\caption{Comparison of octagon symbol alphabets. The purple and red panels contain the cyclic orbits of the indicated seeds. Each count exceeds the corresponding number in Table~\ref{tab:octagonlettersummary} by $8$ because the table counts projectively invariant ratios.}
\label{fig:alphabet-comparison}
\end{figure}

We find that the symbol alphabet of $\mathcal{S}(R_{8,2}^{(2)})$ consists of 216 multiplicatively independent letters (or alternatively, 208 multiplicatively independent cross-ratios that are well-defined under rescaling every momentum twistor $Z_i$ independently). These include 198 rational functions of four-brackets, specifically:
\begin{itemize}
\item $68$ four-brackets: all $\binom84=70$ ordered four-brackets except $\br{1357}$ and $\br{2468}$;
\item $96$ quadratic factors, written using
\begin{equation}
\begin{aligned}
\br{a(bc)(de)(fg)}&=\br{abde}\br{acfg}-\br{abfg}\br{acde}\,, \\
\br{ab(cde)\cap(fgh)}&=\br{abde}\br{cfgh}+\br{abec}\br{dfgh}+\br{abcd}\br{efgh}\,;\label{eq:quadratic-letters}
\end{aligned}
\end{equation}
the seven dihedral seeds are $\br{12(345)\cap(678)}$ and
\begin{equation}\label{eq:quadratic-seeds}
\begin{gathered}
\br{1(23)(45)(67)}\,,\quad \br{1(23)(45)(68)}\,,\quad \br{1(23)(45)(78)}\,,\\
\br{1(28)(34)(56)}\,,\quad \br{1(28)(34)(57)}\,,\quad \br{1(28)(34)(67)}\,;
\end{gathered}
\end{equation}
\item $32$ cubic factors of the form $\br{A\cap B\cap C\cap D}=\det(W_A,W_B,W_C,W_D)$, where $W_{abc}\cdot Z=\br{abcZ}$; with labels modulo eight, the three dihedral seeds are
\begin{equation}\label{eq:cubic-seeds}
\br{\bar2\cap\bar4\cap(568)\cap\bar8}\,,\quad \br{\bar2\cap(245)\cap\bar8\cap(856)}\,,\quad \br{\bar2\cap(245)\cap\bar6\cap(681)}\,;
\end{equation}
\item and the two four-mass discriminant polynomials $\mathcal D_{1357}$ and $\mathcal D_{2468}$, where
\begin{align}
\mathcal D_{1357}&=(p_{15}p_{37}-p_{13}p_{57}-p_{17}p_{35})^2-4p_{13}p_{57}p_{17}p_{35}\,,\quad p_{ij}=\br{i\,i{+}1\,j\,j{+}1}\,.\label{eq:discriminant-polynomials}
\end{align}
\end{itemize}
The first 196 of these are cluster variables of the $\Gr(4,8)$ cluster algebra (after fixing an appropriate overall sign for each), while the last two are not. The remaining 18 letters are algebraic functions of four-brackets, and are exactly the same as in the two-loop NMHV octagon~\cite{He:2019jee,He:2020vob}. Fig.~\ref{fig:alphabet-comparison} summarizes how this alphabet compares to previously computed octagon alphabets.

\begin{figure}[H]
  \centering
\begin{tikzpicture}[
  x=2.55cm,y=-2.05cm,
  mutable/.style={rectangle,minimum width=10mm,minimum height=4.6mm,inner sep=0pt,
                  line width=.55pt,font=\small},
  frozen/.style={rectangle,draw,fill=black!7,minimum width=14.5mm,
                 minimum height=7mm,inner sep=0pt,line width=.55pt,font=\small},
  edgeQ/.style={-{Stealth[length=2.1mm,width=1.45mm]},line width=.55pt,
                shorten <=1.1pt,shorten >=1.1pt},
  indexQ/.style={font=\footnotesize\bfseries,text=blue!65!black,inner sep=0pt}
]
\node[frozen] (q0) at (-.92,-.56) {$\langle 1234\rangle$};
\foreach \id/\col/\row/\pl in {
  1/0/0/1235,2/1/0/1236,3/2/0/1237,
  5/0/1/1245,6/1/1/1256,7/2/1/1267,
  9/0/2/1345,10/1/2/1456,11/2/2/1567}{
  \node[mutable] (q\id) at (\col,\row) {$\langle \pl\rangle$};
  \pgfmathtruncatemacro{\siteQ}{3*\row+\col+1}
  \node[indexQ] at ([xshift=5.1mm,yshift=3.5mm]q\id.center) {\siteQ};
}
\foreach \id/\col/\row/\pl in {
  4/3/0/1238,8/3/1/1278,12/3/2/1678,
  13/0/3/2345,14/1/3/3456,15/2/3/4567,16/3/3/5678}{
  \node[frozen] (q\id) at (\col,\row) {$\langle \pl\rangle$};
}
\foreach \src/\dst in {
  0/1,
  1/2,2/3,3/4,5/6,6/7,7/8,9/10,10/11,11/12,
  1/5,2/6,3/7,5/9,6/10,7/11,9/13,10/14,11/15,
  6/1,7/2,8/3,10/5,11/6,12/7,14/9,15/10,16/11}{
  \draw[edgeQ] (q\src) -- (q\dst);
}
\end{tikzpicture}
  \caption{The initial seed of the $\mathrm{Gr}(4,8)$ cluster algebra. Shaded boxes indicate frozen variables. The blue labels identify the mutation sites in~(\ref{eq:mutationsequence}).}
  \label{fig:octagonquiver}
\end{figure}
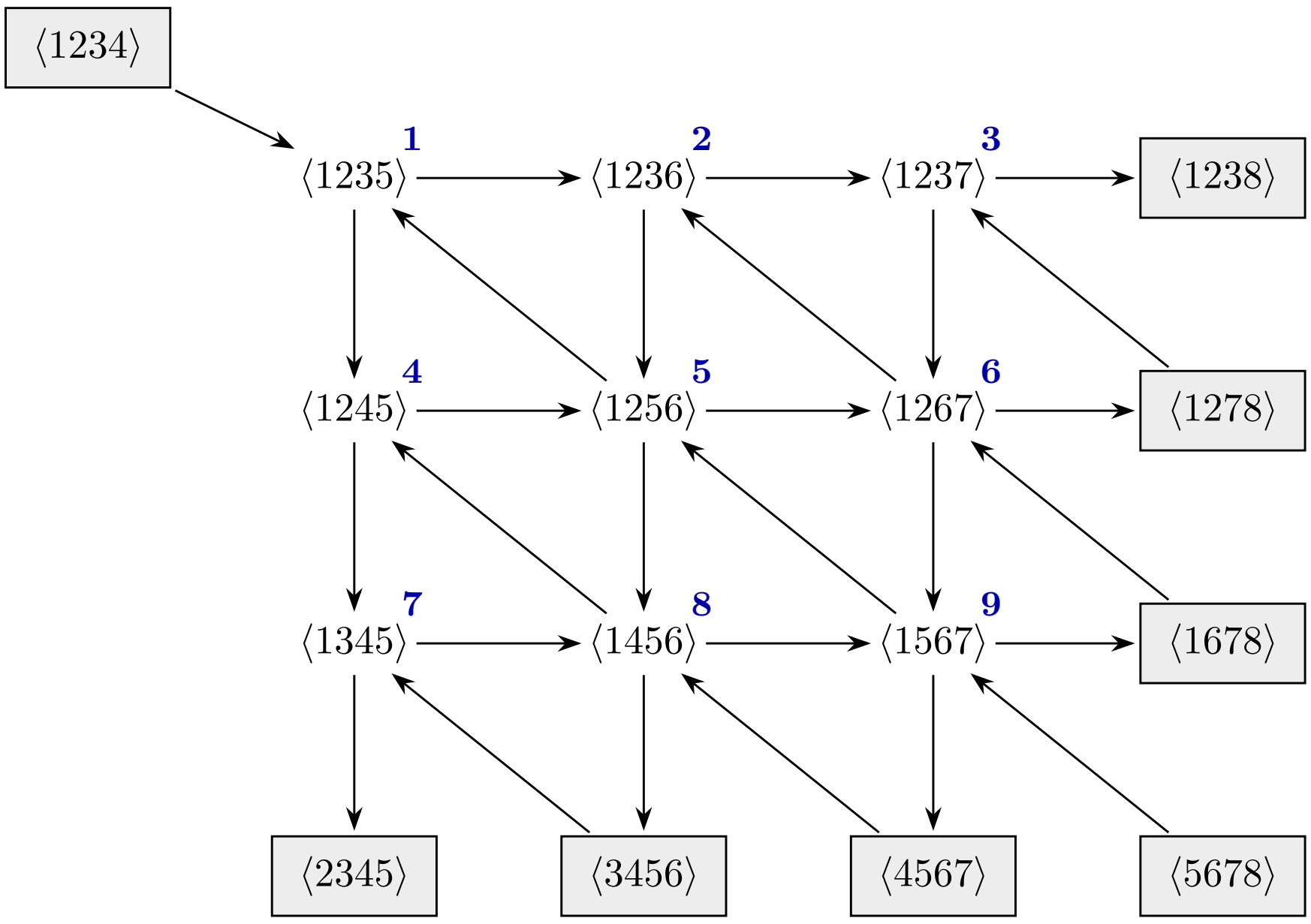

All 196 cluster variables in the symbol alphabet can be obtained, up to dihedral symmetry, along a single path of 14 mutations in the $\mathrm{Gr}(4,8)$ cluster algebra. Starting from the initial seed shown in Fig.~\ref{fig:octagonquiver}, we mutate successively at the vertices labeled
\begin{align}
  (1, 2, 3, 8, 5, 6, 2, 9, 1, 2, 5, 6, 5, 9)\,,
  \label{eq:mutationsequence}
\end{align}
in the order indicated. The 17 variables of the initial seed and the 14 new variables encountered along this path form a set of 31 distinct variables. Taking their dihedral image yields precisely the 68 Pl\"ucker coordinates, 96 quadratic and 32 cubic letters listed above.

\section{The symbol bootstrap}\label{sec:bootstrap}

As an independent cross-check of the Ward identity computation, we now determine $\mathcal{S}(R_{8,2}^{(2)})$ via the symbol bootstrap. The conditions we use are summarized in Table~\ref{tab:bootstrap-counts1}. We construct an ansatz alphabet by gathering all letters known to appear in eight-point amplitudes in the literature. Imposing these conditions uniquely fixes the symbol, in complete agreement with the Ward identity computation. This offers a highly nontrivial cross-check of our result and provides strong evidence that the symbol bootstrap approach is well-suited for computing higher multiplicity amplitudes~\cite{Cao:2026octagon,Cao:2026symbol}. In the rest of this section we briefly describe the starting ansatz for the bootstrap and constraints listed in Table~\ref{tab:bootstrap-counts1}.

\begin{table}[H]
	\centering\small
	\begin{tabular}{@{}lr@{}}
		\toprule
		Condition & Parameters\\
		\midrule
		Ansatz: integrability, physical first entries, and Galois parity & $870243$\\
		$+$ Dihedral symmetry & $55013$\\
		$+$ Absence of spurious poles & $803$\\
		$+$ Smooth collinear limit & $2$\\
		\bottomrule
	\end{tabular}
	\caption{Number of remaining free parameters after imposing the homogeneous constraints listed. As discussed in the text, no homogeneous constraints can fix the last two parameters. Instead they can be determined by imposing that $\mathcal{S}(R_{8,2}^{(2)})$ behaves correctly under a collinear limit.}
	\label{tab:bootstrap-counts1}
\end{table}

\paragraph{The symbol ansatz, single-valuedness, integrability, and first-entry condition.}
Recall from Sec.~\ref{sec:82} that our 105-element Yangian invariant basis consists of 103 rational invariants $Y_i$ and two four-mass box invariants $B_{1357}$ and $B_{2468}$ that are respectively odd under $P_1 : \sqrt{\mathcal D_{1357}}\mapsto-\sqrt{\mathcal D_{1357}}$ and $P_2: \sqrt{\mathcal D_{2468}}\mapsto-\sqrt{\mathcal D_{2468}}$. Since the branch of each $\sqrt{\mathcal{D}}$ is an arbitrary choice, the symbol for the full amplitude must be even under both and should hence have the form
\begin{equation}
	\Sym\bigl(R_{8,2}^{(2)}\bigr)=\sum_{i=1}^{103} S_i^{+,+}\, Y_i +S_{1357}^{-,+}\,B_{1357}+S_{2468}^{+,-}\, B_{2468}\,,
	\label{eq:amplitude-ansatz}
\end{equation}
where each coefficient is a weight-four symbol that has the indicated parities under $P_1, P_2$. We take as an ansatz the 224-letter symbol alphabet
\begin{equation}
        \mathcal A_{224}=\mathcal A_{204}^{\mathrm{rat}}\cup\mathcal A_{18}^{\mathrm{alg}}\cup\{\mathcal D_{1357},\mathcal D_{2468}\}\,,
        \label{eq:literature-last-entry-alphabet}
\end{equation}
which is the union of the 204 rational and 18 algebraic letters of the three-loop MHV amplitude~\cite{Li:2021bwg} with the two four-mass-box discriminants observed in the special scalar component of two-loop N$^2$MHV~\cite{He:2022ujv}. A general weight-$w$ symbol $\mathcal{S} = \sum_I c_I \,\,\phi_{a_1} \otimes \cdots \otimes \phi_{a_w}$ corresponds to a function only if it satisfies the integrability condition
\begin{equation}
	\sum_I c_I\,\phi_{a_1}\otimes\cdots\otimes\bigl(d\log\phi_{a_k}\wedge d\log\phi_{a_{k+1}}\bigr)\otimes\cdots\otimes\phi_{a_w}=0\,,\qquad k=1,\ldots,w-1\,.
	\label{eq:integrability}
\end{equation}
Imposing~\eqref{eq:integrability} together with the physical first-entry condition that only dual conformally invariant combinations of four-brackets of the form $\langle i\,i{+}1\,j\,j{+}1\rangle$ can appear in the first entry, we find an 8445-dimensional space of weight-4 integrable symbols that is even under both parities and a 204-dimensional space that is even under one parity and odd under the other. As a result, our starting ansatz has $103\times8445+2\times204=870243$ free parameters.

Already at this stage, we observe that $\langle1(23)(46)(78)\rangle$ and its cyclic images are absent. These are precisely the eight letters observed in the three-loop MHV amplitude but absent from all two-loop octagon amplitudes. In other words, physical first entries and integrability are sufficient to restrict the 224-letter alphabet down to the 216 described in Sec.~\ref{sec:alphabet}.

\paragraph{Dihedral symmetry.}
The symbol~(\ref{eq:amplitude-ansatz}) must be invariant under dihedral symmetry acting on the particle labels; we find that imposing this condition on the ansatz reduces the number of free parameters to 55013.

\paragraph{Spurious pole cancellation.} On general physical grounds, the amplitude should have poles only when a four-bracket of the form $\langle i\,i{+}1\,j\,j{+}1\rangle$ vanishes. However, individual Yangian invariants in the ansatz~(\ref{eq:amplitude-ansatz}) have altogether 112 spurious factors in their denominators, falling into the nine dihedral orbits shown in Table~\ref{tab:spurious-orbits}; since we have already imposed dihedral symmetry, it suffices to check one representative per orbit.

\begin{table}[H]
        \centering\small
        \renewcommand{\arraystretch}{1.12}
        \begin{tabular}{@{}clr@{}}
                \toprule
                $a$ & Representative $P$ & Orbit size\\
                \midrule
                $1$ & $\br{1346}$                  & $8$\\
                $2$ & $\br{1456}$                  & $8$\\
                $3$ & $\br{1356}$                  & $16$\\
                $4$ & $\br{6(12)(45)(78)}$         & $16$\\
                $5$ & $\br{6(12)(35)(78)}$         & $16$\\
                $6$ & $\br{6(12)(34)(78)}$         & $16$\\
                $7$ & $\br{1567}$                  & $16$\\
                $8$ & $\br{4(56)(71)(23)}$         & $8$\\
                $9$ & $\br{45(123)\cap(678)}$      & $8$\\
                \midrule
                \multicolumn{2}{@{}l}{Total}        & $112$\\
                \bottomrule
        \end{tabular}
        \caption{Spurious poles of the ansatz, up to dihedral symmetry.}
        \label{tab:spurious-orbits}
\end{table}

On each representative divisor $P=0$, we require
\begin{equation}
        \sum_{\alpha=1}^{105}\bigl(\res_{P=0}Y_\alpha\bigr)\,\mathcal B_P\bigl(\Sym(F_\alpha)\bigr)=0\,,
        \label{eq:spurious-operator}
\end{equation}
where $\res_{P=0}Y_\alpha$ is the coefficient of $P^{-1}$ and $\mathcal B_P$ acts entry-wise by projecting out the leading behavior of each symbol letter $\phi$ near $P=0$. One subtlety in this calculation is keeping track of the branches of the square roots, which can be handled numerically.

\paragraph{Smooth collinear limit.}
Finally, we consider the $k$-preserving collinear limit shown in~(\ref{eq:kpreservingcollinear}). To start with, we impose \emph{collinear finiteness}, which demands that under the $p_7\parallel p_8$ collinear limit parameterized by~(\ref{eq:collinear_parameterization}), all $\log \epsilon$ terms in the coefficients of the resulting seven-point Yangian invariants cancel out. Next, \emph{splitting independence} demands that in the now finite limit ($\epsilon \to 0$), all dependence on $\tau$ and $\sigma$, which parameterize the direction of approach to the collinear limit, should cancel, leaving a result expressible entirely in terms of the familiar 42-letter seven-point symbol alphabet~\cite{Drummond:2014ffa}. Remarkably, we find that imposing these two conditions is enough to fix all but 2 parameters in our ansatz.

\paragraph{Homogeneous ambiguity.}
Two other natural conditions that one could impose are smoothness of the $k$-decreasing collinear limit given in~(\ref{eq:kdecreasingcollinear}) and spacetime parity invariance. We find that imposing these additional constraints does not fix either of the remaining parameters in the ansatz; they are automatically satisfied. Actually it is easy to understand why: all the constraints we have discussed so far are homogeneous, and hence could never say anything about the overall multiplicative normalization of the ansatz. In addition, the product of the tree-level N${}^2$MHV amplitude and the two-loop MHV amplitude satisfies all the homogeneous constraints discussed above. Since this product is linearly independent of $R_{8,2}^{(2)}$, the two-parameter family remaining in the last row of Table~\ref{tab:bootstrap-counts1} is spanned by the symbols of $R_{8,2}^{(2)}$ and $R_{8,2}^{(0)}R_{8,0}^{(2)}$.

\paragraph{}
The remaining two parameters can be determined in several ways, for example by requiring that $\mathcal{S}(R_{8,2}^{(2)})$ exactly reduces to $\mathcal{S}(R_{7,2}^{(2)})$ in the $k$-preserving collinear limit. The resulting symbol agrees with the Ward identity computation of Sec.~\ref{sec:ward}. In the next section we discuss several other inhomogeneous constraints that can be used to fix the result or to serve as cross-checks.

\section{Consistency checks}\label{sec:checks}

The Ward identity and bootstrap computations yield the same symbol for $R_{8,2}^{(2)}$, providing a nontrivial cross-check. We have verified both the $k$-preserving and $k$-decreasing collinear limits, finding agreement with the known seven-point results $R_{7,2}^{(2)}$ and $R_{7,1}^{(2)}$ (the former obtained by parity from the latter)~\cite{Dixon:2020cnr}. We also confirm agreement with the component $\chi_1^1\chi_2^1\chi_3^2\chi_4^2\chi_5^3\chi_6^3\chi_7^4\chi_8^4$ of the superamplitude $R_{8,2}^{(2)}$, which was computed in~\cite{He:2022ujv}\footnote{The ancillary file of~\cite{He:2022ujv} contains a typo that renders the loaded result non-integrable;  \texttt{Chi01} in the file should be $\chi(0)/\chi(1)$ as defined in the main text, instead of $\chi(0)$ as defined in the file header.}. In the remainder of this section we describe three additional consistency checks: extended Steinmann relations, $\mathbb{R}^{1,1}$ kinematics, and multi-Regge kinematics.

\subsection{Extended Steinmann relations}

The extended Steinmann relations forbid overlapping multi-particle channels containing three or more particles from appearing in any pair of adjacent symbol entries.

\begin{figure}[t]
\centering
\includegraphics[width=.65\textwidth]{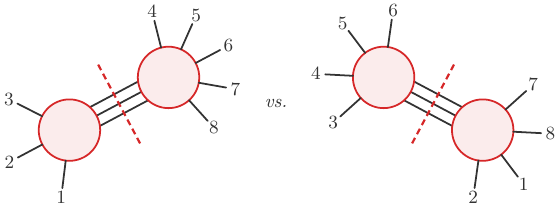}
\caption{An example pair of overlapping multi-particle channels.}\label{fig:steinmann-channels}
\label{fig:steinmann}
\end{figure}

More precisely, the original Steinmann relations (see~\cite{Cahill:1973qp,Caron-Huot:2016owq}) assert that the double discontinuity in any pair of overlapping channels (see Fig.~\ref{fig:steinmann}) vanishes in the amplitude. The implication of this constraint on infrared-finite observables, however, depends on the choice of subtraction scheme~\cite{Dixon:2016nkn,He:2021mme}. Unlike at six and seven points, where there exists a subtraction (called ``BDS-like''~\cite{Alday:2009dv}) that removes all multi-particle invariants from the denominator of~(\ref{eq:BDS}), at eight points no dual conformally invariant choice eliminates both three- and four-particle invariants simultaneously~\cite{Dixon:2016nkn}; one can only remove either set at a time.

In order to harness the Steinmann relations, we therefore switch from the BDS-subtracted amplitude to the minimal subtraction scheme of~\cite{Golden:2019kks}, which encapsulates the infrared divergences in a quantity $M_8^{\rm min}$ that depends solely on the adjacent two-particle invariants $x_{i,i+2}^2$ and therefore has no multiparticle cuts. The minimally subtracted ratio $\mathcal E_{8,2}$ is defined and related to $R_{8,2}$ by
\begin{equation}
	\mathcal E_{8,2}\equiv\frac{\mathcal A_{8,2}}{\mathcal A_{8,0}^{(0)}M_8^{\rm min}}=R_{8,2}\exp[F_8 ]\,, \quad F_8 \equiv \log \frac{M_8^{\rm BDS}}{M_8^{\rm min}}\,,\quad M_8^{\rm BDS} \equiv  \frac{\mathcal A_{8,0}^{\rm BDS}}{\mathcal A_{8,0}^{(0)}}\,.
\end{equation}
The price to pay is that $\mathcal E_{8,2}$ is not dual conformally invariant; its symbol involves the infinity bi-twistor through letters such as $\br{i\,i{+}1\,I}$. If we expand $\mathcal{E}_{8,2}$, $R_{8,2}$ and $F_8$ in powers of $g$, using the same superscript notation as shown in~(\ref{eq:BDS}), then the $\mathcal{O}(g^4)$ terms in the first equation imply, at symbol level, that
\begin{equation}
	\Sym(\mathcal E_{8,2}^{(2)})-\Sym(R_{8,2}^{(2)})=\Sym(R_{8,2}^{(1)})\shuffle\Sym(F_8^{(1)})+\frac12 R_{8,2}^{(0)}\bigl[\Sym(F^{(1)}_8)\shuffle\Sym(F^{(1)}_8)\bigr]\,,\label{eq:minimal-shift}
\end{equation}
where $\shuffle$ denotes the shuffle product of symbol words. Here $F_8^{(1)}$ is given explicitly in Appendix A of~\cite{Golden:2019kks}.

In terms of $\mathcal E_{8,2}^{(2)}$, the original Steinmann relation implies that
\begin{equation}
	\mathop{\rm Disc}_{x_{ij}^2=0}\mathop{\rm Disc}_{x_{kl}^2=0}\mathcal E_{8,2}^{(2)}=0\,,\qquad \forall\,\, i<k<j<l~(\text{cyclically})\,,
	\label{eq:steinmann}
\end{equation}
whenever $|i-j|\geq3$ and $|k-l|\geq3$, and the interlacing condition $i<k<j<l$ (cyclically) encodes the overlap of the two channels (see Fig.~\ref{fig:steinmann-channels}). At symbol level, taking the discontinuity in a channel acts on the first entry; specifically, for a weight-$w$ symbol $\mathcal S=\sum_I c_I\,\phi_{a_1}\otimes\cdots\otimes\phi_{a_w}$, we have
\begin{equation}
	\operatorname{Disc}_{x_{ij}^2=0}\,\mathcal S=\sum_I c_I\,\operatorname{Disc}_{x_{ij}^2=0}(\log\phi_{a_1})\;\phi_{a_2}\otimes\cdots\otimes\phi_{a_w}\,,
	\label{eq:disc-first-entry}
\end{equation}
where the coefficient $\operatorname{Disc}_{x_{ij}^2=0}(\log\phi_a)$ is nonzero only when $\phi_a$ has a zero or pole at $x_{ij}^2=0$. A sequential double discontinuity therefore probes the first two entries, and the Steinmann condition~\eqref{eq:steinmann} becomes
\begin{equation}
	\operatorname{Disc}_{x_{kl}^2=0}\operatorname{Disc}_{x_{ij}^2=0}\,\mathcal S{=}\sum_I c_I\,\operatorname{Disc}_{x_{ij}^2=0}(\log\phi_{a_1})\,\operatorname{Disc}_{x_{kl}^2=0}(\log\phi_{a_2})\;\phi_{a_3}\otimes\cdots\otimes\phi_{a_w}=0
	\label{eq:steinmann-symbol}
\end{equation}
for all overlapping pairs $i<k<j<l$ (cyclically). The extended Steinmann relations~\cite{Caron-Huot:2019bsq} promote this from a constraint on the first two entries to every adjacent pair: defining $\operatorname{Disc}^{(m)}$ to act on the $m$-th entry of the symbol in the same manner as~\eqref{eq:disc-first-entry} acts on the first,
\begin{equation}
	\operatorname{Disc}_{x_{kl}^2=0}^{(m)}\operatorname{Disc}_{x_{ij}^2=0}^{(m)}\,\mathcal S=0\,,\qquad i<k<j<l\;\;(\text{cyclically})\,,\qquad m=1,\ldots,w{-}1\,.
	\label{eq:extended-steinmann-disc}
\end{equation}

We have checked that our result for the symbol $\mathcal{S}(R_{8,2}^{(2)})$ (after changing to the minimally subtracted ratio $\mathcal{S}(\mathcal{E}_{8,2}^{(2)})$) satisfies the extended Steinmann relations~(\ref{eq:extended-steinmann-disc}). Indeed, an alternative to the bootstrap sequence presented in Sec.~\ref{sec:bootstrap} is to first impose the extended Steinmann relations directly on the ansatz. This leads to the bootstrap count shown in Table~\ref{tab:bootstrap-counts2}.

\begin{table}[H]
        \centering\small
        \begin{tabular}{@{}lr@{}}
                \toprule
                Condition & Parameters\\
                \midrule
                Ansatz: integrability, physical first entries, and Galois parity & $870243$\\
                + Extended Steinmann (minimal subtraction) & $175772$\\
                + Dihedral symmetry & $11154$\\
                + Absence of spurious poles & $134$\\
                + Collinear finiteness & $28$\\
                + Splitting independence & $0$\\
                \bottomrule
        \end{tabular}
        \caption{Number of remaining free parameters after imposing the constraints listed. Note that our application of the extended Steinmann relations requires using minimal rather than BDS subtraction, so the overall factor is fixed by one-loop input, allowing for a unique bootstrap solution.}
        \label{tab:bootstrap-counts2}
\end{table}

\subsection{\texorpdfstring{$\mathbb R^{1,1}$}{R1,1} kinematics}\label{sec:r11}

\begin{figure}[t]
\centering
\begin{tikzpicture}[x=1.1cm,y=1.1cm,
  null edge/.style={thick,postaction={decorate},
    decoration={markings,mark=at position .55 with {\arrow{>}}}}]
  \coordinate (x8) at (0,0);
  \coordinate (x1) at (2.2,0);
  \coordinate (x2) at (2.2,.7);
  \coordinate (x3) at (3.8,.7);
  \coordinate (x4) at (3.8,2.2);
  \coordinate (x5) at (1.6,2.2);
  \coordinate (x6) at (1.6,1.5);
  \coordinate (x7) at (0,1.5);
  \foreach \i/\j in {8/1,2/3,4/5,6/7}
    \draw[null edge,blue!70!black] (x\i) -- (x\j);
  \foreach \i/\j in {1/2,3/4,5/6,7/8}
    \draw[null edge,orange!75!black] (x\i) -- (x\j);
  \foreach \i/\placement in {1/below right,2/below right,3/below right,
    4/above right,5/above left,6/above left,7/above left,8/below left}
    \fill (x\i) circle (1pt) node[\placement] {$x_{\i}$};
  \draw[->,blue!70!black] (4.8,.15) -- (5.45,.15) node[right] {$x^+$};
  \draw[->,orange!75!black] (4.8,.15) -- (4.8,.8) node[above] {$x^-$};
\end{tikzpicture}
\caption{A null zigzag with eight vertices in dual coordinates. The odd and even edges run along the $x^+$ and $x^-$ light-cone directions, respectively.}
\label{fig:r11-zigzag}
\end{figure}
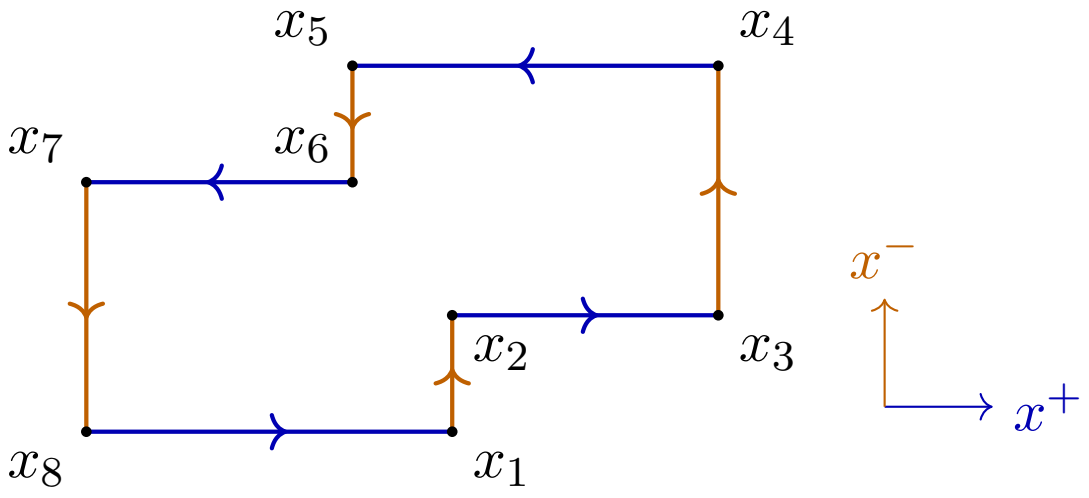

One interesting limit is to consider scattering kinematics restricted to $\mathbb R^{1,1}$, where particles move along the two light-cone directions as depicted in Fig.~\ref{fig:r11-zigzag}. The amplitudes of $\mathcal{N} = 4$ SYM theory greatly simplify in this limit while retaining interesting nontrivial features. For example, all odd-multiplicity amplitudes vanish for generic kinematic configurations. Dual superconformal symmetry reduces to $\mathfrak{psl}(2|2)\oplus\mathfrak{psl}(2|2)$~\cite{Caron-Huot:2011dec}, and we can parameterize the kinematic data with
\begin{equation}
\begin{aligned}
    Z_{2a-1}&=(Z_{2a-1}^1,0,Z_{2a-1}^3,0)\propto(1,0,x_{2a-1}^-,0)\,,\cr
    Z_{2a}&=(0,Z_{2a}^2,0,Z_{2a}^4)\propto(0,1,0,x_{2a}^+)
\end{aligned}
\end{equation}
and
\begin{equation}
    \chi_{2a-1}=(\chi_{2a-1}^1,0,\chi_{2a-1}^3,0)\,,\quad\chi_{2a}=(0,\chi_{2a}^2,0,\chi_{2a}^4)\,.
\end{equation}
In particular, momentum twistors with odd and even labels live in orthogonal $\mathbb P^1$ subspaces of $\mathbb P^3$. We therefore adopt the notation
\begin{equation}
    \langle2i{-}1\,2j{-}1\rangle:=\det\left(\begin{matrix}
        Z_{2i-1}^1&Z_{2j-1}^1\\Z_{2i-1}^3&Z_{2j-1}^3
    \end{matrix}\right),\quad[2i\,2j]:=\det\left(\begin{matrix}
        Z_{2i}^2&Z_{2j}^2\\Z_{2i}^4&Z_{2j}^4
    \end{matrix}\right),
\end{equation}
and then define
\begin{equation}
\begin{aligned}
(ijk)&=\frac{\delta^{0|2}\big(\br{ij}\chi_k+\br{jk}\chi_i+\br{ki}\chi_j\big)}{\br{ij}\br{jk}\br{ki}}\,,
& (1357)&=(135)(571)=(357)(713)\,,\nonumber\\
\{ijk\}&=\frac{\delta^{0|2}\big([ij]\chi_k+[jk]\chi_i+[ki]\chi_j\big)}{[ij][jk][ki]}\,,
& \{2468\}&=\{246\}\{682\}=\{468\}\{824\}\,.
\end{aligned}
\end{equation}

For $n=4,6$, no nontrivial cross-ratios can be built, so $n=8$ is the first nontrivial amplitude in $\mathbb R^{1,1}$ kinematics; it depends on the two cross-ratios
\begin{equation}
v=\frac{\br{13}\br{57}}{\br{17}\br{35}}\,,\qquad
w=\frac{[24][68]}{[28][46]}\,.
\label{eq:r11-cross-ratios}
\end{equation}
The two-loop MHV amplitude was obtained at arbitrary even multiplicity~\cite{Heslop:2010kq,Caron-Huot:2011dec}, and~\cite{Caron-Huot:2013vda} obtained all $k+L=3$ amplitudes at eight points, namely, one-loop N$^2$MHV, two-loop NMHV, and three-loop MHV. For the two-loop N$^2$MHV octagon that is our central object of attention, only the maximal OPE discontinuity of a particular component was computed in~\cite{Sever:2012qp}. Here we obtain the complete weight-four symbol by reducing that of the four-dimensional superamplitude. We find
\begin{equation}
    \begin{aligned}
        \left.\Sym(R_{8,2}^{(2)})\right|_{\mathbb{R}^{1,1}}
        &=(1357)\{2468\}\left[\mathcal F_1(v,w)+\frac{v+w}{v-w}\mathcal F_2(v,w)+\frac{1+vw}{1-vw}\mathcal F_3(v,w)\right]\,.\label{eq:r11-result}
    \end{aligned}
\end{equation}
The symbols of the pure functions $\mathcal F_{1,2,3}$ are included in the ancillary file. Altogether they contain six symbol letters
\begin{equation}
\{v,1+v,w,1+w,v-w,1-vw\}\,,
\label{eq:r11-alphabet}
\end{equation}
but $1 - v w$ does not appear in $\mathcal{F}_2$, $v - w$ does not appear in $\mathcal{F}_3$, and while both appear in $\mathcal{F}_1$, they never appear in the same symbol word. Ref.~\cite{He:2021fwf} conjectured that octagons in $\mathbb R^{1,1}$ are linear combinations of functions on two overlapping $A_2$ cluster alphabets $\{v,1+v,w,1+w,v-w\}$ and $\{v,1+v,w,1+w,1-vw\}$ at all loop orders; in other words, $v-w$ and $1-vw$ cannot appear in the same term. Our result provides the first evidence that the conjecture holds at $k+L=4$.

\subsection{The multi-Regge limit}\label{sec:mrk}

We use our two-loop symbol~\eqref{eq:amplitude-ansatz} at generic kinematics to test the predictions of Duhr, Li and Zhang~\cite{Duhr:2026iqc} for three-Reggeon exchange in the multi-Regge limit of the octagon. We consider the zigzag Mandelstam region $\{4,7\}$, in which only legs 4 and 7 among the produced gluons have negative energy. For gluon helicities $(--+\,h_4h_5h_6h_7\,+)$, we test all three independent N$^2$MHV configurations $h=h_4h_5h_6h_7\in\{--++,-+-+,+--+\}$.

\begin{figure}[htbp]
\centering
\begin{tikzpicture}[x=1.62cm,y=1cm]
  \draw[thin] (-0.27,0)--(5.27,0);
  \foreach \x/\leg in {0/{3^{+}},1/{4^{+}},2/{5^{-}},3/{6^{-}},4/{7^{+}},5/{8^{+}}}{
    \fill (\x,0) circle (1.5pt);
    \node[above] at (\x,0.07) {$\leg$};
  }
  \foreach \x in {1,4} {\draw (\x,0) circle (3.8pt);}
  \foreach \x/\i in {1.5/1,2.5/2,3.5/3}
    {\node[below] at (\x,-0.03) {$\tau_{\i}$};}
\end{tikzpicture}
\caption{Outgoing gluons in decreasing rapidity for $h=+--+$. Superscripts denote helicity and circles mark the negative-energy legs in the zigzag region.}
\label{fig:mrk-zigzag}
\end{figure}
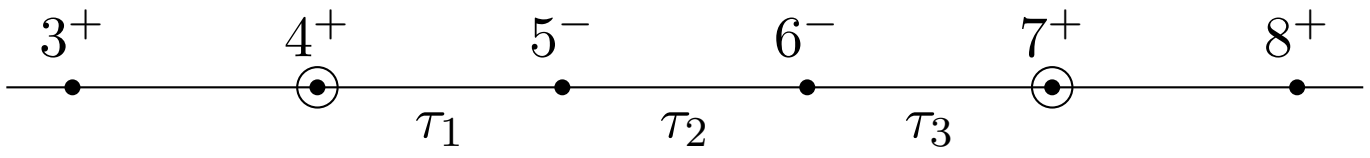

In multi-Regge kinematics (MRK)~\cite{DelDuca:2016lad}, legs 1 and 2 are incoming and the outgoing gluons have strongly ordered rapidities $y_3\gg\cdots\gg y_8$ at comparable transverse momenta. Here $y_j=\tfrac12\log|p_j^+/p_j^-|$ and $p_j^\pm=p_j^0\pm p_j^3$. We express the first entries of our symbol in terms of the twelve cross-ratios $q_{i,i+3}$ for $i=1,\ldots,8$ and $q_{i,i+4}$ for $i=1,\ldots,4$. With $p_{ij}=\br{i\,i{+}1\,j\,j{+}1}$ as in~\eqref{eq:discriminant-polynomials}, we define
\begin{equation}
 \label{eq:physical-first-entries}
 q_{ij}=\frac{p_{i,j+1}p_{i+1,j}}{p_{ij}p_{i+1,j+1}}\,,\qquad
 \tau_k=\sqrt{q_{8,k+2}\,q_{1,k+3}}\,,\qquad k=1,2,3\,.
\end{equation}
The indices of $q_{ij}$ are cyclic modulo eight. Each positive variable $\tau_k$ tends to zero as the rapidity gap between legs $k+3$ and $k+4$ grows (see Fig.~\ref{fig:mrk-zigzag}). With $p_j=x_j-x_{j-1}$, the six transverse points are $\mathbf x_a=x_{a+1}^1+i x_{a+1}^2$ for $a=1,\ldots,6$ in the frame with vanishing incoming transverse momenta. Writing $\mathbf x_{ab}=\mathbf x_a-\mathbf x_b$, we parametrize the transverse kinematics by the cross ratios
\begin{equation}
 \label{eq:mrk-rho}
 \rho_i=\frac{\mathbf x_{i+2,2}\,\mathbf x_{16}}
                  {\mathbf x_{i+2,6}\,\mathbf x_{12}}\,,\qquad i=1,2,3\,.
\end{equation}
In the M\"obius frame $(\mathbf x_1,\mathbf x_2,\mathbf x_6)=(1,0,\infty)$ these reduce to $\rho_i=\mathbf x_{i+2}$. The MRK limit corresponds to $\tau_i\to0$ with $\rho_i$ and their conjugates $\bar\rho_i$ fixed.

For each helicity configuration $h$, the BDS-normalized amplitude in MRK reads
\begin{equation}
    \mathcal R_h^{(L)}=\lim_{\tau_i\to0}\frac{(\mathcal A_{8,0}^{(0)}R_{8,2}^{(L)})_h}{(\mathcal A_{8,0}^{(0)}R_{8,2}^{(0)})_h}.
\end{equation}
In the phase convention of~\cite{Duhr:2026iqc}, the contributions from two- and three-Reggeon exchange in the $t$ channel, denoted by $\mathcal W_h$ and $\mathcal T_h$ respectively, enter as
\begin{equation}
 e^{i\Phi_{\rm BDS}}\mathcal R_h
 =1+(2\pi i)\mathcal W_h+(2\pi i)^2\mathcal T_h\,,\qquad
 \Phi_{\rm BDS}=2\pi\,\frac{\Gamma_{\rm cusp}}{4}
 \log\left|\frac{\rho_3}{\rho_3-\rho_1}\right|^2\,.
\end{equation}
We extract the symbol of the weight-2 function $\mathcal T_h^{(2)}$ following the procedure detailed in~\cite{DelDuca:2018raq,Duhr:2026iqc} and compare with the BFKL-EFT predictions in~\cite{Duhr:2026iqc}. For each of the three helicity configurations, we find perfect agreement with the symbols of the predicted functions in the ancillary file \texttt{nonMHV3Reggeon.m} of~\cite{Duhr:2026iqc}. For example, we find
\begin{equation}
\begin{aligned}
 \Sym\!\left(\mathcal T_{+--+}^{(2)}\right)
 &=\frac{1}{2} R_{235}(1-\bar R_{356})\,(A\otimes B+B\otimes A)\,,
 \label{eq:mrk-three-reggeon}\\
 A&=\left|\frac{(1-\rho_1)(1-\rho_3)}{\rho_1}\right|^2\,,
 \qquad B=\left|1-\frac{\rho_3}{\rho_1}\right|^2\,,
\end{aligned}
\end{equation}
with $R_{bac}=\mathbf x_{ba}\mathbf x_{c1}/(\mathbf x_{bc}\mathbf x_{a1})$.

\section{Outlook}\label{sec:outlook}

In this paper we have demonstrated a computational approach for harnessing both the $\bar{Q}$- and, for the first time, $Q^{(1)}$ equations to compute N${}^{> 1}$MHV amplitudes in planar $\mathcal{N}=4$ super-Yang-Mills theory. As an application, we have computed the symbol of the two-loop eight-particle N${}^2$MHV superamplitude $R_{8,2}^{(2)}$. We express the result in a basis of 105 linearly independent Yangian invariants, with each coefficient being a pure weight-4 symbol drawn from an alphabet of 208 multiplicatively independent cross-ratios.

As reviewed in the introduction, all evidence available to date supports the hypothesis~\cite{Golden:2013xva} that six- and seven-particle amplitudes in SYM theory can be expressed, at any finite loop order $L$, in terms of weight-$2L$ multiple polylogarithm functions with symbol alphabets given respectively by the 9 and 42 multiplicatively independent cross-ratios that can be formed from the cluster variables of the $\Gr(4,6)$ and $\Gr(4,7)$ cluster algebras. It is an interesting problem to understand the pattern of symbol letters that appear in higher-point amplitudes, and we tabulate the current status for $n=8$ in Table~\ref{tab:octagonlettersummary}. Note that MHV and NMHV amplitudes are expected to be multiple polylogarithms to all loop orders~\cite{Arkani-Hamed:2012zlh}.

\begin{table}[H]
        \centering\small
        \renewcommand{\arraystretch}{1.12}
        \begin{tabular}{@{}cccc@{}}
                \toprule
                $L$ & MHV & NMHV & N${}^2$MHV \\
                \midrule
                1 & $-$ & 60 & 64 \\
                2 & 108 & 190 & \color{red}208\color{black} \\
                3 & 214 & \color{teal}{260}\color{black} & ? \\
                4 & \color{teal}{282}\color{black} & ? & ? \\
                5 & ? & ? & ? \\
                \bottomrule
        \end{tabular}
        \caption{The number of multiplicatively independent, projectively invariant symbol letters in the $L$-loop eight-particle superamplitudes, with our result shown in red and previously published numbers in black based on~\cite{Caron-Huot:2011zgw,He:2019jee,Li:2021bwg}. The one-loop MHV amplitude, after BDS-normalization, is zero. The three-loop NMHV and four-loop MHV entries shown in teal are taken from the forthcoming work~\cite{Cao:2026octagon}. Moving one step to the right in the table is strict inclusion, as is moving one down and one to the left.}
        \label{tab:octagonlettersummary}
\end{table}

Many interesting open questions remain, including understanding more systematically the action of the $Q^{(1)}$ equations on bosonic combinations of Yangian invariants (to sidestep our brute-force calculational approach), extending our Yangian approach that harnesses both the $\bar{Q}$ and $Q^{(1)}$ equations to collect data on N${}^2$MHV amplitudes at higher $L$ and $n$, understanding whether the approach can be useful for amplitudes beyond multiple polylogarithms, exploring whether any patterns related to the $\Gr(4,8)$ cluster algebra are imprinted on the symbol $\mathcal S(R_{8,2}^{(2)})$ (such as an analog of cluster adjacency~\cite{Drummond:2017ssj,Drummond:2018dfd,Drummond:2018caf,Golden:2019kks,Hsu:2026sjg}), possibly finding a more compact representation for it, and uplifting our symbol result to the full weight-four function.

\section*{Acknowledgements}

We are grateful to Song He, Xuhang Jiang, Jiahao Liu, Shruti Paranjape, Marcos Skowronek and He-Chen Weng for helpful discussions. QC is supported by the Westlake Fellows Program at Westlake University. This work was supported in part by the US Department of Energy under contract DE-SC0010010 Task F (MS, YT, AV). AI systems were used to implement the calculational algorithms described. The authors take full responsibility for the scientific content.

\appendix

\section{Conventions}
\label{app:conventions}

Lowercase indices $a,b = 1,\ldots,4$ label bosonic momentum-twistor components, and uppercase indices $A, B = 1,\ldots,4$ label $SU(4)$ components. We use
\begin{align}
    \langle i\,j\,k\,l\rangle = \varepsilon_{abcd} Z_i^a Z_j^b Z_k^c Z_l^d\,,
    \qquad
    (i\,j\,k)_a = \varepsilon_{abcd} Z_i^b Z_j^c Z_k^d
\end{align}
and $\bar{i} = (i{-}1\,i\,i{+}1)$, with original particle labels understood to be cyclic mod $n$; the label $n+1$ always denotes the collinear insertion in the construction of the Ward identities.
The BDS ansatz~\cite{Bern:2005iz} in $(4-2\varepsilon)$ dimensions is defined with the MHV tree included:
\begin{equation}
\begin{aligned}
    \mathcal A_{n,0}^{\rm BDS}=\mathcal A_{n,0}^{(0)}\exp\left[\sum_{L=1}^\infty\tilde g^{2L}\left(f^{(L)}(\varepsilon)\mathcal M_n^{(1)}(L\varepsilon)+C^{(L)}+E_n^{(L)}(\varepsilon)\right)\right],\label{eq:BDS-factor}
    \quad
    g^2 = \frac{g_{\rm YM}^2 N_c}{16 \pi^2}\,,\\
    \mathcal A_{n,0}^{(0)}=\frac{\delta^{4}(p) \delta^8(q)}{\langle12\rangle\langle23\rangle\cdots\langle n1\rangle},
    \quad
    \tilde g^2=2g^2(4\pi e^{-\gamma_E})^{\varepsilon}\,,
    \quad
    p=\sum_i\lambda_i\tilde\lambda_i\,,
    \quad
    q=\sum_i\lambda_i\eta_i\,.
\end{aligned}
\end{equation}
It captures all infrared divergences, as well as the dual conformal anomaly, whose kinematic dependence is fixed at one loop and whose coefficient is proportional to the cusp anomalous dimension~\cite{Drummond:2007au}; consequently BDS-subtracted amplitudes~(\ref{eq:BDS}) are infrared-finite and dual conformally invariant to all orders in perturbation theory. An explicit expression for $\mathcal M_n^{(1)}(\varepsilon)=\mathcal A_{n,0}^{(1)}/(2(4\pi e^{-\gamma_E})^\varepsilon\mathcal A_{n,0}^{(0)})$ through order $O(\varepsilon^0)$ can be found in~\cite{Bern:2005iz}. As a result of this definition, tree-level MHV amplitudes are simply $R_{n,0}^{(0)}=1$ and tree-level NMHV amplitudes are
\begin{align}
    R_{n,1}^{(0)}=\sum_{i<j} [1\,i\,i{+}1\,j\,j{+}1]
\end{align}
in terms of the momentum supertwistor five-bracket
\begin{align}
     [a\,b\,c\,d\,e]=\frac{\delta^{0|4}(\chi_a\br{bcde}+\text{cyc})}{\br{abcd}\br{bcde}\br{cdea}\br{deab}\br{eabc}}\,.
\end{align}
Our convention for the dual coordinates is $x_i=(i\,i{+}1)$, $p_i=x_i-x_{i-1}=\lambda_i\tilde\lambda_i$, $p_{ij}=\br{i\,i{+}1\,j\,j{+}1}\propto(x_i-x_j)^2$ and $\theta_i-\theta_{i-1}=\lambda_i\eta_i$. The momentum supertwistors $\mathcal Z_i=(Z_i|\chi_i)=(\lambda_i,\mu_i|\chi_i)$ are defined by $\mu_i=x_i\lambda_i$ and $\chi_i=\theta_i\lambda_i$.

\bibliographystyle{JHEP}
\bibliography{refs}
\end{document}